\documentclass[11pt]{article}
\usepackage[margin=1in]{geometry}
\usepackage{amsmath}
\usepackage{amssymb}
\usepackage{booktabs}
\usepackage{array}
\usepackage{tabularx}
\usepackage{graphicx}
\usepackage{siunitx}
\usepackage{hyperref}
\usepackage{caption}
\usepackage[section]{placeins} 
\usepackage{everypage}
\usepackage{tikz}
\usetikzlibrary{positioning,arrows.meta,calc}
\newcommand{\kJa}{kJ\,mol\textsuperscript{$-1$}}
\newcommand{\Jma}{J\,mol\textsuperscript{$-1$}}

\title{Pre-registered stop rules for binary-assessment ensembles in thermodynamic screening: a protocol, two informative systems and two negative gates}
\author{I.~Radulov}
\date{28 November 2026 (version 1.1; version 1.0: 24 November 2026)}

\begin{document}
\maketitle

\begin{abstract}
\noindent
Computational screening with CALPHAD thermodynamics usually treats one published assessment as ground truth, even though independent assessments of the same binary systems disagree. We describe a protocol that merges every available binary assessment of a ternary system into an ensemble of databases, retains only the combinations whose merged database reproduces each of its binaries (edge check), computes one scalar observable for each survivor, and applies three pre-registered stop rules (survival, lineage coverage, and signal against noise) before any interpretation.

\smallskip\noindent
For Nd--Fe--B (78 of 84 combinations survive) and Al--Fe--Mn (78 of 144), both computed before the gates were adopted, the ensemble quantifies the spread of a formation-energy threshold and attributes it to specific edges: Fe--B from 1000~K upward in Nd--Fe--B, and the Al--Mn edge (94--99\,\% of the variance) in Al--Fe--Mn. For Ni--Mn--Sn the gates failed on all three criteria (24 of 154 survive, one Ni--Sn lineage, signal-to-noise 1.35 against a required factor of 2); the planned test against transformation temperatures was not run. The main cause is two incompatible lattice stabilities of fcc Sn among the source files. For Cr--Fe--Ni a frozen and hashed pilot found the $\sigma$-phase observable invisible at the chosen composition (0 of 81 survivors above the noise floor), so the question on sublattice conventions remains unanswered.

\smallskip\noindent
We state one deviation from our own pre-registration procedure. Negative gates are reported as results, not as failures of the method.
\end{abstract}

\section{Introduction}

Screening studies built on CALPHAD thermodynamics normally take one published assessment per binary system and treat the result as fact. Yet many binary systems have five or more assessments, and these disagree in unary reference states, in lattice stabilities and in the way ordered phases are described. A single assessment therefore hides an uncertainty that can be measured: the spread between the assessments themselves. Probabilistic approaches to CALPHAD uncertainty exist~\cite{Honarmandi2019}. The ensemble used here is simpler and empirical. It asks how much a derived quantity moves when the published binary descriptions are combined in every admissible way.

An ensemble is only as good as its members, and assembling it from files written by different groups fails in ways that are easy to miss. Merged databases can lose pure-element terms, carry two definitions of the same lattice stability, or contain a phase that appears on an edge without the interaction terms that keep it in check. A protocol for such ensembles therefore needs two parts. One is a rule that decides which combinations are admissible. The other is a set of stop rules, written with their numbers before any result exists, that decide whether the ensemble is informative enough to interpret at all.

We apply one protocol to four ternary systems. Nd--Fe--B, first reported in an earlier note~\cite{Radulov2026Stage4}, is the reference case; here it receives new robustness and attribution analyses. Al--Fe--Mn is a transfer demonstration for a system with many ordered-phase descriptions. Both were computed before the gate procedure was adopted, so neither was gated. Ni--Mn--Sn and Cr--Fe--Ni are the two systems with pre-registered stop rules, and in both the gate failed. The paper reports all four outcomes with the causes we could identify. The terms lineage, model class and signal-to-noise ratio are defined in Section~\ref{sec:terms}.

The contribution is methodological. We generate no new experimental data, and in the first two systems the ensemble thresholds are not compared with measurements. We offer a worked protocol, its stop rules, and four cases. They show what the protocol delivers when the ensemble is well-behaved and what it refuses to deliver when it is not.

\section{Protocol}

The protocol has six steps. Each is fixed before the ensemble of a new system is computed. Changes made after results are seen are labelled as sensitivity runs.

\subsection{Terms}
\label{sec:terms}

\textbf{Lineage.} A group of assessment files that derive from one published assessment: a file header says ``based on'' or ``modified from'' another file of the set, or the files share authorship and data. We read lineages from the header text, not from a comparison of parameters. Files of one lineage are not independent assessments.

\textbf{Model class.} A group of files that describe one phase with the same sublattice model, for example an ordered bcc phase with two or four sublattices. Files of different classes cannot be merged without changing their meaning, so classes are used to select files. In Cr--Fe--Ni the three conventions for the $\sigma$ phase (A, B, C) are model classes.

\textbf{Signal-to-noise ratio.} The signal $S$ is the spread of the observable between compositions or classes, measured as the interquartile range of the ensemble medians. The noise $N$ is the spread caused by the choice of assessments at one composition, measured as the median interquartile range of the ensemble. Gate G3 tests the ratio $S/N$ (Section~\ref{sec:gates}).

\subsection{File collection and unary audit}
\label{sec:audit}

For each binary edge of the ternary we collect every assessment available as a TDB file in an SGTE-style collection~\cite{HALLSTEDT2025102833} (2773 files parsed, no parse failures). Before any merge, an audit script (audit rule v2) reads the file text and reports, per system:
\begin{itemize}
  \item whether the target phase is defined on the binary edges or only in a full ternary assessment;
  \item unary end-members that files of the same system define differently;
  \item ordered phases whose interstitial site ratio disagrees with their disordered part, a defect that pycalphad refuses;
  \item files that carry more than one order--disorder description of the same lattice.
\end{itemize}
A file is excluded only for a stated structural reason: it does not load or compute, its reference functions differ from the others, it carries a phase on an edge that must be free of it, or it models the target-related phase with an incompatible sublattice model or not at all. A flag from the audit is a hint for file selection, not evidence of harm. A conflicting unary can be irrelevant when the phase does not compete.

\subsection{Merge and edge check}

One file per edge is combined into one database by a merge script that compares shared functions and reports conflicts. The edge check then asks whether the merged database reproduces each of its binaries. On every edge, equilibria are computed with the binary file and with the merged database at $T = 800$, 1200 and 1600~K and $x = 0.05$ to $0.95$ in steps of $0.1$ (30 points per edge). A point matches if the phase sets are equal and the Gibbs energies differ by at most 1~\Jma. If the solver does not converge, the point is recomputed leaving out one phase at a time, and the lowest converged energy is taken. If that also fails, the point counts as unverified. An edge passes with no mismatch and at most two unverified points. A combination survives if all three edges pass (edge-check rule v2).

A second rule (v3) compares lattice families instead of phase names. It was formulated after the Al--Fe--Mn results had been seen and is reported only as a sensitivity. The Nd--Fe--B ensemble of the earlier note was checked with the strict 1~\Jma{} tolerance and without the fallback step.

\subsection{Observable}

The observable is one scalar per surviving combination. For Nd--Fe--B and Al--Fe--Mn it is the formation-energy threshold $\Delta G_f^{*}(T)$ introduced in the earlier note~\cite{Radulov2026Stage4}. It is the energy of the competing assemblage at the target composition, with the target phase suppressed, relative to the pure elements. A ternary compound must lie below this value to be stable.
\begin{equation}
\Delta G_f^{*}(T) = G_{\mathrm{comp}}(T) - \sum_i x_i \, G_i^{\mathrm{SER}}(T)
\label{eq:threshold}
\end{equation}
Energies are per mole of atoms and are given in \kJa{} throughout; ``threshold'' below always means this quantity. For Ni--Mn--Sn the same threshold is tested against measured transformation temperatures. For Cr--Fe--Ni the observable is the stabilisation energy $S$ of the $\sigma$ phase, the difference between the equilibrium energy with $\sigma$ suspended and with $\sigma$ allowed.

The observables share three properties. Each is one number per combination. Each comes from equilibrium energies, with no fitting. And each varies across the ensemble only through the choice of assessments, so the spread across combinations reflects that choice.

\subsection{Pre-registered gates}
\label{sec:gates}

After the edge check and the observable, and before any interpretation, three gates are applied once.
G1 (survival) requires a minimum number of surviving combinations.
G2 (coverage) requires that every lineage or model class on an edge keeps enough survivors, so that the ensemble does not collapse to one source.
G3 (informativeness) requires the signal between compositions or classes to exceed the noise from the choice of assessment.
If a gate fails, the outcome is recorded as ``descriptor not informative for this system'', the topic is closed, and the analysis script refuses to run. The numbers are chosen with a written reason before any computation.

\begin{table}[htbp]
\centering
\caption{Gates of the two pre-registered systems.}
\label{tab:gates}
\small
\renewcommand{\arraystretch}{1.4}
\begin{tabularx}{\textwidth}{@{}>{\raggedright\arraybackslash}p{3.2cm}>{\raggedright\arraybackslash}X>{\raggedright\arraybackslash}X@{}}
\toprule
 & Ni--Mn--Sn & Cr--Fe--Ni \\
\midrule
G1 survival & at least 40 of 154 combinations & at least 60 of 288 combinations \\
G2 coverage & at least 2 lineages on each edge & each $\sigma$ class has a Cr--Fe file with at least 5 survivors \\
G3 informativeness & $S \ge 2N$ at 1000~K ($S$: spread of the row medians; $N$: typical ensemble interquartile range) & $S > 0.05$~\kJa{} in at least 80\,\% of the survivors at 900~K \\
Fixed before the run & criteria written and time-stamped; no formal freeze & frozen and hashed \\
\bottomrule
\end{tabularx}
\end{table}

Nd--Fe--B and Al--Fe--Mn were computed before the gate procedure was adopted, so they are not gated. We do not apply the gates to them afterwards, because criteria chosen after the results are known would not be a test. They are reported as a reference case and a transfer demonstration.

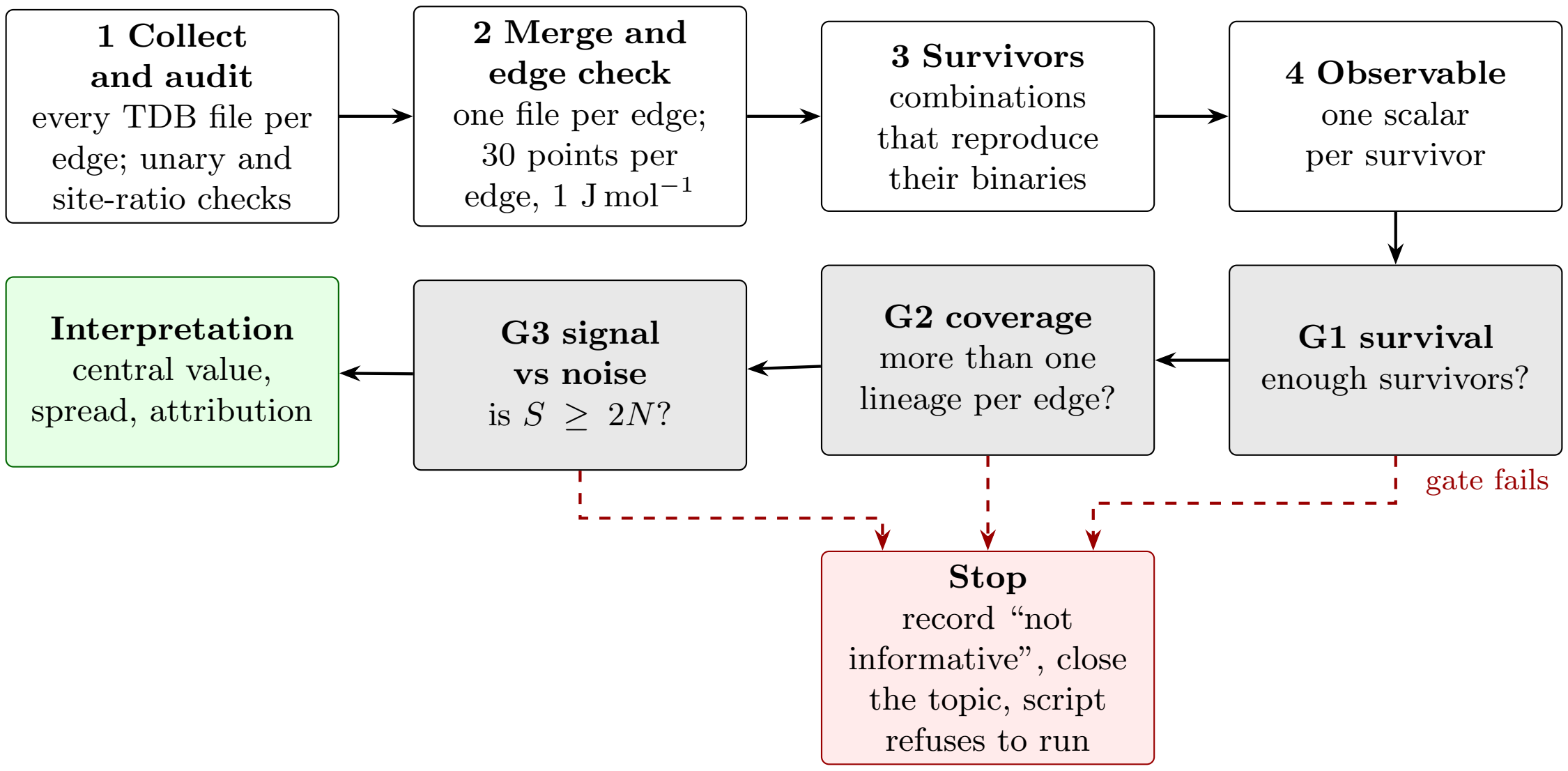
\begin{figure}[htbp]
\centering
\begin{tikzpicture}[
  node distance=5mm and 7mm,
  box/.style={draw, rounded corners=2pt, minimum height=18mm, text width=29mm, align=center, font=\footnotesize},
  gate/.style={box, fill=gray!18},
  go/.style={box, fill=green!10, draw=green!40!black},
  stop/.style={box, fill=red!8, draw=red!60!black},
  arr/.style={-{Stealth[length=2mm]}, thick},
  darr/.style={-{Stealth[length=2mm]}, thick, dashed, red!60!black}]
  \node[box] (a) {\textbf{1 Collect and audit}\\ every TDB file per edge; unary and site-ratio checks};
  \node[box, right=of a] (b) {\textbf{2 Merge and edge check}\\ one file per edge; 30 points per edge, 1~\Jma};
  \node[box, right=of b] (c) {\textbf{3 Survivors}\\ combinations that reproduce their binaries};
  \node[box, right=of c] (d) {\textbf{4 Observable}\\ one scalar per survivor};
  \node[gate, below=of d] (g1) {\textbf{G1 survival}\\ enough survivors?};
  \node[gate, below=of c] (g2) {\textbf{G2 coverage}\\ more than one lineage per edge?};
  \node[gate, below=of b] (g3) {\textbf{G3 signal vs noise}\\ is $S \ge 2N$?};
  \node[go, below=of a] (e) {\textbf{Interpretation}\\ central value, spread, attribution};
  \node[stop, below=9mm of g2] (s) {\textbf{Stop}\\ record ``not informative'', close the topic, script refuses to run};
  \draw[arr] (a)--(b); \draw[arr] (b)--(c); \draw[arr] (c)--(d);
  \draw[arr] (d)--(g1); \draw[arr] (g1)--(g2); \draw[arr] (g2)--(g3); \draw[arr] (g3)--(e);
  \draw[darr] (g1.south) -- ($(g1.south)+(0,-4.5mm)$) -| ($(s.north)+(10mm,0)$);
  \draw[darr] (g2.south) -- (s.north);
  \draw[darr] (g3.south) -- ($(g3.south)+(0,-4.5mm)$) -| ($(s.north)+(-10mm,0)$);
  \node[font=\scriptsize, text=red!60!black, anchor=west] at ($(g1.south)+(1.5mm,-2.5mm)$) {gate fails};
\end{tikzpicture}
\caption{Protocol flow. Steps 1 to 4 run left to right along the top row. The three gates are then applied once, in turn, from right to left. Only if all three pass does the analysis proceed to interpretation (green box). If any gate fails (dashed route), the outcome ``descriptor not informative for this system'' is recorded, the topic is closed and the analysis script refuses to run. The numbers behind the gates are written, with their reasons, before the first calculation (Table~\ref{tab:gates}).}
\label{fig:flow}
\end{figure}

\textbf{Why these gates.} Each gate answers one question before interpretation. G1 asks whether enough combinations survive for a spread to mean anything. Its number is set before any edge check, with a written reason. For Ni--Mn--Sn the reason was that six of the seven Mn--Ni files carry ordered-phase descriptions, as in Al--Fe--Mn, where 54\,\% of the combinations survived. We set the bar at 40 of 154 (26\,\%), below that level on purpose. G2 asks whether the survivors still come from more than one lineage. One lineage gives noise, not disagreement between assessments. The Al--Fe edge in Al--Fe--Mn is the example.

G3 asks whether the signal exceeds the noise. For Ni--Mn--Sn the signal $S$ is the interquartile range, across the 25 rows, of the ensemble median threshold. The noise $N$ is the typical interquartile range of the ensemble for a single row. The rule $S \ge 2N$ requires the variation between compositions to be at least twice the variation caused by the choice of assessment. The factor of two is a convention fixed before the run. It is not derived. For Cr--Fe--Ni the noise floor of 0.05~\kJa{} reflects the resolution of a single equilibrium calculation, which is 10 to 50~\Jma. A stabilisation energy below that floor cannot be seen.

\subsection{Environment qualification and freeze-and-hash}

Solver and library versions change results (Section~\ref{sec:lessons}), so each system is run in a named environment of record (pycalphad 0.11.2~\cite{Otis2017}, numpy 2.5.3). Before a new system is run, the environment must reproduce a known survival count combination by combination. For a gated run, the pre-registration note and the scripts are frozen, their sha256 values are written down, and the values are compared on the machine that runs them before the first calculation.

A fault rule separates faults from results. A script or environment fault is fixed, the environment re-qualified and the whole run repeated. A failure caused by the content of an input file stands as a result.

\subsection{Ledger}

Every test is entered in an append-only ledger with the system, model identifier, target, success criterion, outcome (pass, fail, inconclusive, baseline) and a note on whether the criterion was written before the result. Failed predictions and failed gates are entered like successes. Retrospective rows are marked as such.

\section{Informative systems}

In Nd--Fe--B and Al--Fe--Mn the ensemble gives a stable central value, a spread of 0.3 to 2.4~\kJa{} and a clear attribution of that spread to specific assessments. Neither system was gated (Section~\ref{sec:gates}).

\subsection{Nd--Fe--B (reference case)}
\label{sec:ndfeb}

The target is Nd\(_2\)Fe\(_{14}\)B ($x_{\mathrm{Fe}} = 14/17$, $x_{\mathrm{Nd}} = 2/17$, $x_{\mathrm{B}} = 1/17$), which has no counterpart on any binary edge. The ensemble combines 3 Fe--Nd, 7 Fe--B and 4 Nd--B files, 84 combinations in all (Section~\ref{sec:methods}). The set, the survival (78 of 84, 92.9\,\%) and the medians were reported in the earlier note~\cite{Radulov2026Stage4}, together with the mechanism of the six failures (\S3.4 of that note), which all contain the Fe--B file FeB-19Wit. That note used the strict edge check without the fallback step (Section~\ref{sec:audit}). This subsection adds robustness, attribution and the temperature window.

The survival count depends on the 1~\Jma{} tolerance of the edge check; the conclusions do not. Re-admitting the six failed combinations leaves the minimum and maximum unchanged at all eight temperatures and moves the median by at most 0.07~\kJa. Table~\ref{tab:ndfeb} shows six of the eight temperatures.

\begin{table}[htbp]
\centering
\caption{Nd$_2$Fe$_{14}$B threshold over the 78 survivors (reference case).}
\label{tab:ndfeb}
\small
\renewcommand{\arraystretch}{1.2}
\begin{tabular}{@{}rrrrl@{}}
\toprule
$T$ (K) & Median (\kJa) & Range (\kJa) & Liquid fraction$^{a}$ & Dominant edge (variance share) \\
\midrule
800  & $-8.79$ & 0.94 & 0.00 & Fe--Nd (51.0\,\%) \\
1000 & $-7.88$ & 0.81 & 0.00 & Fe--B (36.1\,\%) \\
1300 & $-6.94$ & 1.70 & 0.18 & Fe--B (66.6\,\%) \\
1375 & $-7.07$ & 2.03 & 0.45 & Fe--B (57.6\,\%) \\
1450 & $-7.45$ & 2.22 & 0.67 & Fe--B (55.6\,\%) \\
1600 & $-8.76$ & 2.35 & 1.00 & Fe--B (66.3\,\%) \\
\bottomrule
\end{tabular}
\\[2pt]{\footnotesize $^{a}$ Median fraction of liquid in the competing assemblage.}
\end{table}

\textbf{The median is robust.} We removed all combinations that contain one assessment, in turn for each of the 14 files. The median shifts by at most 0.38~\kJa{} (Nd--B file 98Che at 1300~K), which is 22\,\% of the local range. Thirteen of the 14 files stay below 0.26~\kJa. The file behind the six merge failures has the smallest influence of all, 0.03~\kJa.

\textbf{The spread is attributable.} The share of threshold variance explained by file identity on one edge sums to 92.5--98.3\,\% across the six temperatures, so interactions between edges contribute only 2--8\,\%. A permutation test of the null that thresholds are independent of file identity gives $p < 0.0005$ at every temperature (observed 92.5--98.3\,\% against a 99th percentile of about 30\,\%). The dominant edge changes with temperature: Fe--Nd at 800~K, Fe--B from 1000~K upward.

\textbf{The 78 are not independent draws.} Three files share authorship and data (the Hallemans lineage). Combinations with two or three of them (12 of 78) lie 0.3--0.5~\kJa{} higher than those with none. The ensemble therefore gives a range, not a credible interval.

\textbf{Full ternary assessments sit on the less negative side of the median.} The two full ternaries (Hallemans 1995~\cite{Hallemans1995}, Chen 2019~\cite{Chen2019}), computed with the same kernel, lie above the ensemble median from 1200~K upward. The offsets are 0.05--0.33~\kJa{} for Hallemans and 0.13--0.75~\kJa{} for Chen, which lies at the 81st to 87th percentile at 1375--1600~K. Both stay inside the ensemble range.

\textbf{The temperature window is limited.} All 78 curves peak at 1300--1375~K and then fall. We predicted four features of this turn before the analysis.
\begin{itemize}
  \item The maximum falls at 1300~K in 70 combinations and at 1375~K in 8 (supported).
  \item Liquid is present at 1300~K in 74 of 78 and is the majority phase at 1450~K in all 78. The four exceptions at 1300~K all contain FeB-91Pan (partly failed).
  \item Neither the order of the combinations nor the spread above 1375~K follows the liquid fraction (Spearman $-0.42$, $-0.19$ and $+0.04$ at 1300, 1375 and 1450~K; not supported).
\end{itemize}
The turn is the melting of the competing assemblage. From about 1450~K the competitor is mostly liquid, so the threshold compares a hypothetical solid compound with a melt. The target itself decomposes peritectically at about 1453~K~\cite{LiTamura2019}. We therefore treat 800--1375~K as the interpretable window and do not use the thresholds at 1450 and 1600~K for screening conclusions.

\subsection{Al--Fe--Mn (transfer to a system with many ordered phases)}
\label{sec:alfemn}

The target is the D8\(_{10}\) $\gamma$-brass phase with Fe on the mixed sublattice, at $x_{\mathrm{Al}} = 16/26$ and $x_{\mathrm{Fe}} = x_{\mathrm{Mn}} = 5/26$. Both full ternary assessments (Lindahl et al.\ 2015~\cite{Lindahl2015}, Lindahl and Selleby 2013~\cite{Lindahl2013}) model the Fe-containing phase this way, and no binary file can describe it. The main run combines 4 Al--Fe, 6 Al--Mn and 6 Fe--Mn files, 144 combinations in all. The sources and the exclusions are listed in Section~\ref{sec:methods}.

\textbf{Survival is lower, with identified mechanisms.} Seventy-eight of 144 combinations survive under rule v2 (54\,\%, against 92.9\,\% in Nd--Fe--B); rule v3 gives 103. The 66 failures fall into five groups. One group of 25 combinations is a label artefact: two descriptions of the same ordered bcc phase have identical energy, and the solver reports them under different names. The other 41 are genuine merge failures:
\begin{itemize}
  \item a different Curie temperature for fcc Fe (23 combinations);
  \item an ordered fcc phase that becomes spuriously stable on another edge (6);
  \item a bcc/B2 vacancy model that creates a phantom phase on the Fe--Mn edge (6);
  \item two files that link the same disordered phase to different ordered phases, with solver breakdown (6).
\end{itemize}
Survival therefore depends on how many order--disorder descriptions the binaries carry.

\begin{table}[htbp]
\centering
\caption{Al$_8$(Mn,Fe)$_5$ threshold over the 78 survivors (rule v2).}
\label{tab:alfemn}
\small
\renewcommand{\arraystretch}{1.2}
\begin{tabular}{@{}rrrr@{}}
\toprule
$T$ (K) & Median (\kJa) & Range (\kJa) & Variance explained by Al--Mn file \\
\midrule
800  & $-25.86$ & 1.53 & 99.3\,\% \\
1000 & $-24.77$ & 0.79 & 98.2\,\% \\
1200 & $-24.25$ & 0.52 & 99.4\,\% \\
1400 & $-24.24$ & 0.39 & 97.1\,\% \\
1600 & $-26.71$ & 0.26 & 94.1\,\% \\
\bottomrule
\end{tabular}
\end{table}

The medians of rules v2 and v3 agree to 4~\Jma, so the choice of rule does not matter for the result. All threshold points of the 103 rule-v3 combinations (515 in all) converged directly.

\textbf{One edge carries the spread.} The Al--Mn file explains 94--99\,\% of the variance at every temperature. The reason lies in the file set. The four Al--Fe files that remain after the model-class exclusion belong to one lineage (the Sundman 2009 family), so that edge adds only noise. The Al--Mn edge keeps three independent numerical families (Du, Liu, Jansson), so the effective number of independent assessments on it is three, not six. Restricting an edge to one model class can restrict it to one lineage as well.

The spread shrinks with temperature (1.53 to 0.26~\kJa), the opposite of Nd--Fe--B. At 1400~K the competing assemblage already contains liquid, and at 1600~K it is liquid. The caution of Section~\ref{sec:ndfeb} therefore applies above 1375~K, but we did not test the liquid effect here.

\textbf{The full ternaries sit in the low tail.} With the Fe-containing terms of the target phase removed, the two full ternaries fall at the 10th percentile of the ensemble at 800~K and below the whole ensemble at 1200~K (by 114 and 42~\Jma). Against the ensemble member built from Lindahl's own binary parents they differ by at most 0.16~\kJa, always toward more negative energy. Ternary interaction parameters only lower the energy of the competing assemblage. Binary-only ensembles therefore underestimate its stabilisation by 0.04--0.2~\kJa, which is small against the spread but of known sign. In Nd--Fe--B the full ternaries sit above the median from 1200~K (Section~\ref{sec:ndfeb}); here they lie in the low tail, so their placement does not transfer between systems.

\textbf{A failed prediction.} Before the full run we predicted at most 24 distinct threshold values at 800~K (4 Al--Fe $\times$ 6 Al--Mn), on the argument that the Fe--Mn file is irrelevant when the competing assemblage is stoichiometric. We observed 31. In the combinations with Al--Mn file 99Liu-LB the competitor contains a bcc/B2 solution phase, so the Fe--Mn file does matter, and the low tail of the distribution consists of exactly these combinations. The prediction is entered in the ledger as failed.

\section{Negative gates}

In two systems a pre-registered gate stopped the analysis. Both outcomes are results: the gate did what it was written to do.

\subsection{Ni--Mn--Sn}
\label{sec:nimnsn}

\textbf{Question and design.} Does the ensemble median threshold at 1000~K correlate with the martensitic transformation temperature of 25 first-order rows from the compilation of Heusler data in the supplement (Table S6) of the review by Franco et al.~\cite{Franco2018}? The test is a two-sided Spearman partial correlation, controlling the electron-per-atom ratio, with a paper-level permutation null. The ensemble combines 7 Mn--Ni, 11 Ni--Sn and 2 Mn--Sn files, 154 combinations in all (sources in Section~\ref{sec:methods}). The gates and their numbers (Table~\ref{tab:gates}) were fixed before any edge check. The G1 bar of 40 of 154 (26\,\%) was set on purpose below the 54\,\% survival of Al--Fe--Mn, because six of the seven Mn--Ni files carry ordered-phase descriptions.

\textbf{Result.} All three gates failed.

\begin{table}[htbp]
\centering
\caption{Ni--Mn--Sn: gate results.}
\label{tab:nimnsn}
\small
\renewcommand{\arraystretch}{1.3}
\begin{tabularx}{\textwidth}{@{}>{\raggedright\arraybackslash}p{3.4cm}>{\raggedright\arraybackslash}X>{\raggedright\arraybackslash}p{3.2cm}>{\raggedright\arraybackslash}p{2.6cm}@{}}
\toprule
Gate & Result & Criterion & Verdict \\
\midrule
G1 survival & 24 of 154 (16\,\%); the 130 failures split into 112 + 18 & at least 40 & fail \\
G2 lineages & Mn--Ni 3, Ni--Sn 1, Mn--Sn 2 & at least 2 on each edge & fail (Ni--Sn) \\
G3 informativeness, 1000~K & $S = 1.29$, $N = 0.96$, $S/N = 1.35$ & $S \ge 2N$ & fail \\
\bottomrule
\end{tabularx}
\\[2pt]{\footnotesize $S$ and $N$ in \kJa; the ratio is computed from the unrounded values.}
\end{table}

The ratio is 1.65 at 800~K and 1.38 at 1200~K. A lineage-balanced variant also fails. The correlation test was not run, because the script refuses to run after a failed gate. The edge check itself finished. The thresholds gave 1080 rows with no failed or fallback point, and the same environment gave 78 of 144 on Al--Fe--Mn. The low survival is therefore not a software failure.

\textbf{Cause (post-hoc, descriptive; the verdict does not change).} Of the 130 failures, 112 are combinations that contain one of eight Ni--Sn files ($8 \times 7 \times 2$). These eight define the lattice stability of fcc Sn as $+\mathrm{GHSERSN} + 5510 - 8.46\,T$, the 89Fec value from Fecht et al.~\cite{Fecht1989}. The other three Ni--Sn files (99Gho, 03Mie, 05Liu) and both Mn--Sn files use $+\mathrm{GHSERSN} + 4150 - 5.2\,T$, the 91Din value from Dinsdale~\cite{Dinsdale1991}. The two values differ by $1360 - 3.26\,T$~\Jma, about 1.2~\kJa{} of Sn at 800~K.

In a merged database that carries the first value, fcc Sn competes with the Mn--Sn compounds, and the Mn--Sn edge is no longer reproduced (energy differences of $-19.6$ to $-545$~\Jma). Failures on that edge occur only with the eight files, and the survivors share the other value. The file headers state the two values, and the unary audit run before the merge lists the conflict. After the verdict we read the fcc-Sn parameter in all 154 merged databases (post-hoc check of 24 November; script and result table are part of the deposit). The 112 combinations with one of the eight files carry the 89Fec value and all of them fail on a Sn edge. The 42 combinations with one of the other three files carry the 91Din value, and none of them fails on a Sn edge. In every merged database the value is that of its Ni--Sn file. The failure appears on the Mn--Sn edge and not on the Ni--Sn edge, because the Mn--Sn edge is checked against its own source file, which carries the other value. One swap isolates the effect. With the Mn--Ni file (01Mie) and the Mn--Sn file (01Mie) fixed, the combination with Ni--Sn 03Mie passes, and the one with Ni--Sn 04Liu fails with 7 points off on the Mn--Sn edge (largest difference 315~\Jma).

The other 18 failures are not explained by this conflict. They are Mn--Ni combinations with 07Fra, its variant and 19Wal. They fail through ordered/disordered fcc labels, at energy differences of 0.001~\Jma{} or less.

\textbf{Deviation from our own procedure.} The note was to be frozen and hashed before the edge check, and the run was made before that step. No criterion, number or rule changed after the result, and the gate failed under every wording of the criteria used from 17 to 18 November. The details are in Section~\ref{sec:methods}.

\textbf{What it says.} With these 20 binary files merged by rule v2, the ensemble is too small. The threshold also does not separate compositions from the spread between assessments, so it cannot support a test against transformation temperatures. It does not say that thermodynamics is irrelevant to the transformation. The lost Ni--Sn lineages are not random: they come from a systematic incompatibility of two unary descriptions. That is a finding about how ensembles from independent assessments can fail.

\subsection{Cr--Fe--Ni (methods pilot)}
\label{sec:crfeni}

\textbf{Question and design.} This pilot asks a methods question, not a property question. Does the sublattice convention used for the $\sigma$ phase on the Cr--Fe edge (three classes, A, B, C) shift the $\sigma$ stabilisation energy $S$ by more than the spread caused by the Cr--Ni and Fe--Ni choices? The observable was fixed at one composition, Cr 0.45, Fe 0.45, Ni 0.10, and one primary temperature, 900~K, with 800 and 1000~K as labelled sensitivities. The ensemble combines 6 Cr--Fe, 4 Cr--Ni and 12 Fe--Ni files, 288 combinations in all. This pilot followed the full freeze-and-hash procedure without deviation (Section~\ref{sec:methods}).

\textbf{Result.} Gates G1 and G2 passed; G3 failed.

\begin{table}[htbp]
\centering
\caption{Cr--Fe--Ni Pilot-M: gate results.}
\label{tab:crfeni}
\small
\renewcommand{\arraystretch}{1.3}
\begin{tabularx}{\textwidth}{@{}>{\raggedright\arraybackslash}p{3.4cm}>{\raggedright\arraybackslash}X>{\raggedright\arraybackslash}p{3.2cm}>{\raggedright\arraybackslash}p{2.6cm}@{}}
\toprule
Gate & Result & Criterion & Verdict \\
\midrule
G1 survival & 81 of 288 (28\,\%) & at least 60 & pass \\
G2 coverage, best file per class A / B / C & 15 / 15 / 17 survivors & at least 5 each & pass \\
G3 $\sigma$ visible, 900~K & 0 of 81 with $S > 0.05$~\kJa & at least 80\,\% & fail \\
\bottomrule
\end{tabularx}
\end{table}

The class analysis was not run. Before recording the result we checked that it was a result and not a fault. The $\sigma$ phase is in the equilibrium at the target composition in only 4 of 81 survivors at 900~K and in none at 1000~K, and where it is present $S$ is positive but at most $5\times 10^{-5}$~\kJa. With $\sigma$ suspended and allowed the energies are identical for every Cr--Fe file and every class, so the suspension works and $\sigma$ is simply not stable there. The prior we wrote down before the run (``the convention matters, with a moderate chance of inconclusive'') was not borne out. A G1 failure had been foreseen; a G3 failure had not.

\textbf{Post-hoc diagnosis (does not change the gate).} The questions were fixed before the run. At the target composition the equilibrium is bcc + fcc (or bcc + ordered L1\(_2\)) in 77 of 81 survivors at 900~K, with $\sigma$ present in 5 of the 243 point sets. On the Cr--Fe binary, $\sigma$ is in the equilibrium at Cr 0.45 and 0.50 at 800--1000~K in all six source files. Adding 10~at.\,\% Ni, which brings in fcc, takes it out. The $\sigma$ phase then lies above the stable pair by about 2 to 190~\Jma{} (file medians 13--104~\Jma{} at 900~K).

\textbf{What it says.} In the merged databases of this file set, $\sigma$ is not stable at this composition for any Cr--Fe description, so $S$ cannot discriminate between conventions here. On the Cr--Fe binary itself, $\sigma$ is stable at 800--1000~K and $S$ is well measurable (0.04--0.58~\kJa{} at $x_{\mathrm{Cr}} = 0.45$--$0.50$, above the noise floor in all six files at 900~K; a post-hoc check on the six source files, reproduced on two machines). The failure of G3 is therefore caused by the 10~at.\,\% Ni and not by the scale of the observable. Whether the convention matters elsewhere in composition and temperature is unanswered, not answered ``no''. A follow-up at another point, with its point chosen from the literature $\sigma$ field, would be a new pre-registered experiment and not a rescue of this one.

\section{Cross-system lessons}
\label{sec:lessons}

The four systems differ in how many combinations survive and in what the ensemble can then say.

\begin{table}[htbp]
\centering
\caption{The four systems side by side.}
\label{tab:cross}
\small
\renewcommand{\arraystretch}{1.25}
\begin{tabularx}{\textwidth}{@{}lrrrXXX@{}}
\toprule
System & Raw & Survivors & Survival & Gates fixed in advance & Formal freeze & Outcome \\
\midrule
Nd--Fe--B & 84 & 78 & 92.9\,\% & no (reference case) & n/a & informative \\
Al--Fe--Mn & 144 & 78 & 54\,\% & no (reference case) & n/a & informative \\
Ni--Mn--Sn & 154 & 24 & 16\,\% & yes (time-stamped) & no & G1, G2 and G3 failed \\
Cr--Fe--Ni & 288 & 81 & 28\,\% & yes & yes (hashed) & G3 failed \\
\bottomrule
\end{tabularx}
\\[2pt]{\footnotesize ``No'' under \emph{Gates fixed in advance} (Nd--Fe--B, Al--Fe--Mn) means that the system was computed before the gate procedure existed; no gate was applied and none failed. ``No'' under \emph{Formal freeze} (Ni--Mn--Sn) means that the gate numbers were written and time-stamped before the edge check, but the note was not frozen and hashed before the run (Section~\ref{sec:nimnsn}). The gate result is not affected by this deviation. n/a: no gates.}
\end{table}

When the ensemble is informative, it shows where the uncertainty sits. The edge that carries the spread is a fingerprint of the system and the temperature, and it cannot be assumed. In Nd--Fe--B the dominant edge passes from Fe--Nd at 800~K to Fe--B from 1000~K upward. In Al--Fe--Mn one edge carries 94--99\,\% of the variance at every temperature, because file selection had collapsed another edge to a single lineage. File count is not independence: the effective number of independent assessments can be much smaller than the number of files.

Survival depends on how the binaries describe ordered phases. It fell from 92.9\,\% in Nd--Fe--B to 54\,\% in Al--Fe--Mn. The Nd--Fe--B count comes from the first run (6 November), which used the strict 1~\Jma{} edge check without the fallback step. A later rerun with rule v2 (Stage 5 engine, same merge order) gives the same 78 survivors and the same six failures, with thresholds agreeing to 0.003~\kJa; the two counts are therefore comparable. In Al--Fe--Mn the binaries carry several order--disorder descriptions that do not fit together across authors. A phase defined in only one or two binaries can appear on the third edge without the interaction terms that keep it in check. The audit of Section~\ref{sec:audit} flags such files before any merge.

Incompatible unary descriptions end an ensemble before it starts. In Ni--Mn--Sn two sources define the lattice stability of fcc Sn differently, and 112 of the 130 failed combinations are explained by it. This is a property of the input files, visible in their headers, and no choice of scripts would change it. It also shows why G2 matters. The surviving ensemble had one Ni--Sn lineage, so its spread did not measure disagreement between assessments.

Environment and solver versions are part of the method. Two unrelated causes once gave 75 survivors where 78 were expected: parallel workers wrote the same intermediate file, and a newer pycalphad reported phase labels differently at energy differences of 1~\Jma{} or less (Section~\ref{sec:methods}). We therefore fix an environment of record and make the reproduction of a known survival count, combination by combination, a precondition for any new run. A third silent failure, a failing selection inside a try/except in the analysis code, left saved quantities empty without affecting the thresholds. The common pattern is a silent error from shared state or a version change.

Writing criteria and hashes first bought something concrete. In Cr--Fe--Ni the frozen note and the recorded hashes let us say, without argument, that the gate failed under the criteria as written and that the run was valid. In Ni--Mn--Sn the written criteria, even without a formal freeze, showed exactly what existed before the run and what did not. In Al--Fe--Mn the prediction written before the full run (at most 24 distinct values) failed and is recorded as failed. That led to the finding that the Fe--Mn file matters when the competitor contains a solution phase. A gate that can fail, and a ledger that records failures like successes, keep a negative outcome interpretable.

\section{Limitations}

\begin{itemize}
  \item \textbf{Only two of the four systems were gated in advance.} Nd--Fe--B and Al--Fe--Mn were computed before the gate procedure was adopted. We have not applied the gates to them afterwards, because criteria set after the results are known would not be a test, and we make no claim about whether they would pass. The Ni--Mn--Sn gate was written down and time-stamped but not formally frozen before the run (Section~\ref{sec:nimnsn}). Only the Cr--Fe--Ni pilot followed the full freeze-and-hash procedure.
  \item \textbf{Binary-only ensembles.} The ensemble contains no ternary interaction parameters. In Al--Fe--Mn this gives a bias of known sign (Section~\ref{sec:alfemn}); in other systems the bias is unknown.
  \item \textbf{Rules changed after results in places.} Rule v3 for the edge check and the exclusion of third-generation files were formulated after test or full runs. Both are stated with their dates, and v3 is a sensitivity only.
  \item \textbf{File selection and lineages are judgements.} Exclusions rest on file headers and on whether a file loads and computes, and lineages are read from header text, not from a comparison of parameters. The 78 survivors of Nd--Fe--B and of Al--Fe--Mn are not independent draws, and the effective number of independent assessments is smaller than the number of files.
  \item \textbf{One composition and few temperatures per system.} The observables are scalar and system-specific, evaluated at a single target composition (and for Cr--Fe--Ni at a single temperature). They are not compared with measurements in the two informative systems.
  \item \textbf{Solver resolution.} A single equilibrium call can stop 10--50~\Jma{} above the true minimum. This is small against kJ-scale spreads, but it is the resolution limit of any single point and it is comparable to the smallest $S$ values on the Cr--Fe edge (0.04--0.1~\kJa).
  \item \textbf{Temperature range.} Above about 1375~K the competing assemblage contains mostly liquid, and the thresholds there are not formation criteria for annealing. We tested the cause of this in Nd--Fe--B only.
  \item \textbf{No new experimental data} were generated, and no claim is made about any measured property of the four systems.
\end{itemize}

\section{Conclusions}

An ensemble of published binary assessments turns a single hidden uncertainty into a measured one when the combinations are admissible. In Nd--Fe--B and Al--Fe--Mn it gave a stable central value, a spread of 0.3--2.4~\kJa{} and an attribution of that spread to specific edges and lineages. In the other two systems the stop rules halted the analysis before it could produce an uninterpretable correlation. In Ni--Mn--Sn the input files are incompatible; in Cr--Fe--Ni the observable is not active at the chosen point. These negative outcomes are results about the input files and the observable. Each has an identified cause, and each leaves the underlying question open.

For screening studies that start from published assessments we recommend:
\begin{enumerate}
  \item Audit the files before merging: unary reference functions, ordered-phase site ratios and the number of order--disorder descriptions per edge.
  \item Write the gates and their numbers, with the reason for each, before any calculation for the system.
  \item Freeze the note and scripts, record their hashes, and compare them on the machine that runs them.
  \item Qualify the environment by reproducing a known survival count before a new system is run.
  \item Keep an append-only ledger in which failed predictions and failed gates are entered like successes.
  \item Report ``unanswered'' separately from ``no''.
\end{enumerate}

\section{Methods}
\label{sec:methods}

This section collects the procedural details that the sections above refer to.

\subsection{File sets}

\textbf{Nd--Fe--B.} The 14 files are Fe--Nd 16Che, 16Wan and 95Hal-LB; Fe--B 01Pal, 02Rom, 08Yos, 19Wit, 20Tak, 91Pan and 94Hal-LB; and Nd--B 16Zho-corrected, 19Che, 95Hal-LB and 98Che. None carries a third-generation header, and the Fe and Nd unary functions start at 298.15~K in all files containing them.

\textbf{Al--Fe--Mn.} The main run uses 4 Al--Fe, 6 Al--Mn and 6 Fe--Mn files. The main sources are Sundman et al.~\cite{AlFe_09Sun} for Al--Fe; Jansson~\cite{AlMn_92Jan}, Du et al.~\cite{AlMn_07Du} and Liu et al.~\cite{AlMn_99Liu} for Al--Mn; and Witusiewicz et al.~\cite{FeMn_04Wit} and Jacob et al.~\cite{FeMn_23Jac} for Fe--Mn. Excluded files, with their reasons:
\begin{itemize}
  \item three Al--Mn files that pycalphad cannot compute (interstitial-ratio defect);
  \item two third-generation Fe--Mn files, whose unary data and magnetic model cannot be merged with the SGTE files; the 24 combinations with the one that loads were computed separately, and all fail;
  \item seven of the eleven Al--Fe files, excluded on 12 November, before the full run: three model the Al\(_8\)Fe\(_5\) phase with a different sublattice model and four do not define it.
\end{itemize}
The two full ternary assessments in the literature are those of Lindahl and Selleby~\cite{Lindahl2013} and Lindahl et al.~\cite{Lindahl2015}. We also hold a file Bur\_2015.TDB (21 phases, sha256 starting 12658a89), which a script distributed with it attributes to the TDBDB database (Burton and Selleby, 2015). Its header gives only the date of writing (30 March 2015), and its reference list cites Lindahl (2013) for the ternary parameters. We therefore identify it by file name and hash only and do not assign it to a published assessment.

\textbf{Ni--Mn--Sn.} The seven Mn--Ni files come from Miettinen~\cite{MnSn_MnNi_01Mie}, Franke~\cite{MnNi_07Fra} (three variants), the description supplied with Hu et al.~\cite{MnNi_11Hu} and Walnsch et al.~\cite{MnNi_19Wal} (two variants). The eleven Ni--Sn files come from Ghosh~\cite{NiSn_99Gho}, Miettinen~\cite{NiSn_03Mie}, H.~S.~Liu et al.~\cite{NiSn_04Liu}, X.~J.~Liu et al.~\cite{NiSn_05Liu}, Zemanov\'a et al.~\cite{NiSn_12Zem}, Dong et al.~\cite{NiSn_13Don}, J.~Liu et al.~\cite{NiSn_13Liu} (two variants, integer and fractional compositions) and Berche et al.~\cite{NiSn_16Ber}, plus two files (21Zha, 22Lia) that are modified from 13Liu and are not cited separately. The two Mn--Sn files come from Miettinen~\cite{MnSn_MnNi_01Mie} and X.~J.~Liu et al.~\cite{MnSn_04Liu}. The lineages, read from the file headers before any calculation, are:
\begin{itemize}
  \item Mn--Ni: Mie01 (01Mie), Fra07 (07Fra and its variants) and Liu08/Wal19 (08Liu, with 19Wal modified from it);
  \item Ni--Sn: the Gho99 family (99Gho, 03Mie, 05Liu), the Liu04 family (04Liu, 12Zem, 13Don, 16Ber) and the Liu13 family (13Liu in two variants, 21Zha, 22Lia);
  \item Mn--Sn: Mie01 and Liu04, with no derivation stated.
\end{itemize}
The eight files with the 89Fec lattice stability are 04Liu, 12Zem, 13Don, 13Liu (two variants), 16Ber, 21Zha and 22Lia.

\textbf{Cr--Fe--Ni.} The ensemble uses 6 Cr--Fe, 4 Cr--Ni and 12 Fe--Ni files. The observable was fixed at Cr 0.45, Fe 0.45, Ni 0.10 and 900~K, with 800 and 1000~K as sensitivities.

\subsection{Pre-registration and freeze}

\textbf{Cr--Fe--Ni.} The pre-registration note and the five scripts were frozen, and their sha256 values were written down and compared on the running machine before the first run. Before the freeze only file headers and the audit output had been read; no merge, edge check or calculation had been made for this system. The run followed the frozen steps once, in order, with no deviation.

\textbf{Ni--Mn--Sn.} The note was to be frozen and hashed before the edge check, and the run was made before that step. Before the run, the gate criteria existed in writing (unchanged since 17 November), the full pre-registration draft was stored with a content hash in the project, and the scripts matched their packaged sha256 values on the machine of the run. What was missing is the formal freeze: renaming the note and writing its hash to the ledger. No criterion, number or rule changed after the result, and the gate failed under every wording of the criteria used from 17 to 18 November.

\subsection{Environment and reproduction}

The environment of record is pycalphad 0.11.2 and numpy 2.5.3. For the first two systems the numpy version was not recorded; the Al--Fe--Mn result was reproduced combination by combination on pycalphad 0.11.2 and numpy 2.5.3 on 18 November.

Two unrelated causes once gave 75 survivors where 78 were expected. First, eight parallel workers wrote the same intermediate file name, which was fixed by tagging every file with the combination identifier. Second, a newer pycalphad (0.12.0) in a cloud container gave 75 of 144 on Al--Fe--Mn. Ordered and disordered phase labels at energy differences of 1~\Jma{} or less were reported differently (164 of 439 mismatches).

In the analysis code of the Nd--Fe--B reference case, a failing selection inside a try/except left the saved competing assemblages empty. The thresholds were not affected, and the error surfaced only when the assemblages were needed.

\section*{Data and code availability}

The scripts for the audit, the edge check, the thresholds, the gates and the analysis, the frozen pre-registration notes with their sha256 values, and the result tables (survivors by file identifier, gate tables and thresholds, and the table of the fcc-Sn check of Section~\ref{sec:nimnsn}) are deposited with this paper on Zenodo (DOI: 10.5281/zenodo.24633246; version 1.0: 10.5281/zenodo.24501701). The TDB input files come from published sources and are not redistributed. The paper names them by file identifier, and the licence of each file is checked at the source. The numbers in this paper can be regenerated by running the scripts on the named source files in the environment of record (pycalphad 0.11.2, numpy 2.5.3).

\section*{Acknowledgements and AI-assistance disclosure}

We would like to thank Hongbin Zhang for fruitful discussions. We thank Victorino Franco and Luis Miguel Moreno-Ramírez for the supplementary tables of their review~\cite{Franco2018}, which provided the compositions and transformation temperatures used to design the Ni--Mn--Sn test, and Huseyin Ucar for sharing Heusler data. We also acknowledge the use of Claude Sonnet 5.5 (Anthropic) in the preparation of this manuscript and of the accompanying code; the author reviewed the final content and retains full responsibility for it.

\bibliographystyle{unsrt}
\bibliography{refs}

\end{document}